\documentclass[11pt]{article}
\usepackage[T1]{fontenc}
\usepackage{lmodern}
\usepackage[letterpaper,margin=1in]{geometry}
\usepackage{amsmath,amssymb,booktabs,graphicx,microtype}
\usepackage[font=small,labelfont=bf]{caption}
\usepackage{xcolor}
\usepackage{xurl}
\usepackage{hyperref}
\hypersetup{colorlinks=true,linkcolor=blue!60!black,citecolor=blue!60!black,urlcolor=blue!60!black,
  pdftitle={REEF: Self-Configuring Laboratories for Autonomous Scientific Discovery},
  pdfauthor={Sucheendra K. Palaniappan, Ayako Yachie, Yukiko Matsuoka, Samik Ghosh, Hiroaki Kitano}}
\newcommand{\doi}[1]{\href{https://doi.org/#1}{\nolinkurl{#1}}}

\title{REEF: Self-Configuring Laboratories\\ for Autonomous Scientific Discovery}
\author{%
Sucheendra K. Palaniappan$^{1,2,*}$ \quad Ayako Yachie$^{1,2}$ \quad Yukiko Matsuoka$^{1,2}$ \\
Samik Ghosh$^{1,2}$ \quad Hiroaki Kitano$^{1,2,3}$ \\[8pt]
{\small $^{1}$The Systems Biology Institute, Tokyo, Japan} \\
{\small $^{2}$SBX Corporation, Tokyo, Japan} \\
{\small $^{3}$Okinawa Institute of Science and Technology Graduate University, Okinawa, Japan} \\[4pt]
{\small $^{*}$Corresponding author: \href{mailto:sucheendra@sbi.jp}{\texttt{sucheendra@sbi.jp}}}
}
\date{}

\begin{document}
\maketitle

\begin{abstract}
An AI system that carries out a full cycle of scientific discovery must configure its laboratory as well as choose its experiments. Successive experiments often need different equipment, so the system must decide which instruments are installed, how samples and materials move between them and in what order operations run, and revise these decisions as the discovery proceeds. We present REEF (Reconfigurable Experimental Execution Framework), which treats the laboratory configuration as a variable of the discovery process. REEF simulates the equipment, material flows and schedules available at each step and compares policies for changing them. We replayed experiment-by-experiment reconstructions of the discoveries of induced pluripotent stem (iPS) cells and CRISPR-Cas9 on present-day equipment. The best policy depended on the path and on how predictable it was. Over 30 paired simulations per path, a laboratory with a fixed core and mobile modules finished a median of 70 and 96 days earlier than one that installed equipment as each experiment required, assuming two-hour moves. At 48 hours per move, mobility lost 29 days on iPS but saved 25 on CRISPR. Installing every instrument in advance was fastest, but only with the whole sequence known beforehand. When each later experiment had an even chance of being replaced, mobility overtook it in 28 of 30 iPS runs and 19 of 30 CRISPR runs. Two programmes sharing one laboratory finished 84 days sooner than in separate laboratories, whereas sizing the shared inventory to the larger programme delayed them by 122 days. Timings are planning estimates. Physical execution and a laboratory that improves its own configuration policy remain open tests. REEF, its data and all results are available at \url{https://reef.sbx.technology}.
\end{abstract}

\section{When should an AI scientist change the laboratory?}
End-to-end automation of scientific discovery requires an AI scientist to configure its laboratory as well as choose its experiments~\cite{kitano}. A discovery rarely stays within one experimental setup. A sequencing result may prompt a question about a cellular phenotype, and answering it may require different instruments, a new path for the samples and a different order of operations. A system that carries out the entire cycle must therefore design laboratory setups, material handling and control flow, and revise them as the discovery evolves.

Automated science has so far concentrated on the experiments. The robot scientist Adam generated and tested hypotheses within a defined domain~\cite{adam}, a mobile robot carried out chemistry experiments in an existing laboratory~\cite{burger}, and ChemOS~2.0 connects instruments and computational services into self-driving laboratories~\cite{chemos}. Self-building laboratories go further and construct the layout, robot skills and workflows that a new experiment needs~\cite{bai}. MetaBioFab frames laboratory design as two coupled tasks, building the capabilities a goal needs and planning experiments within a configuration, and tests whether a multi-assay workload becomes executable when a modelled instrument is added~\cite{metabiofab}. Both evaluate a laboratory for one goal or workload at a time, and MetaBioFab leaves laboratories whose capabilities evolve with the scientific questions to future work. REEF addresses that evolution. Between the experiments of a real discovery sequence, it asks whether the laboratory should change, how it should change (by installing everything in advance, adding equipment, or moving mobile modules in and out), and whether the change finishes the sequence sooner once queues, failures and the time each change takes are counted.

\begin{figure}[htbp]
\centering
\includegraphics[width=\linewidth]{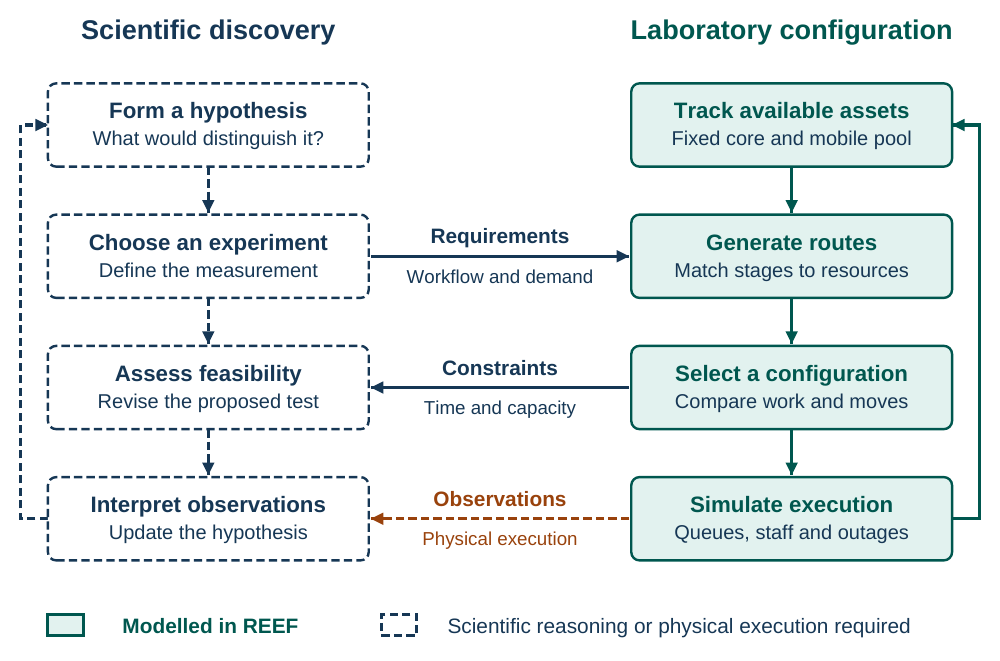}
\caption{The choice of experiment determines the resources required, and resource constraints can change that choice. The left cycle describes scientific decisions. Solid boxes show how REEF maps workflows and sample counts to resource requirements and elapsed times. Closing the dashed observation path requires a physical experiment. Here the experiment sequence is supplied to the simulator.}
\label{fig:1}
\end{figure}

Figure~\ref{fig:1} shows the two decisions as coupled cycles. A hypothesis determines which measurements would distinguish competing explanations. The time and resources needed to obtain them can, in turn, change which experiment the scientist chooses next. REEF models the laboratory cycle and takes the sequence of experiments as input.

Testing configuration policies requires realistic sequences of experiments whose demands change from step to step. We take them from the Discovery Engine lab notebooks~\cite{ips,dou,char}, which reconstruct landmark discoveries experiment by experiment from the original papers. The iPS notebook traces nine papers, mostly from Yamanaka's laboratory, from the cloning of APOBEC-1 in 1994 to iPS cells in 2006. Each experiment produced a reagent that a later experiment used. Two further notebooks trace the paths to CRISPR-Cas9 through the laboratories of Doudna and Charpentier. Together they give an ordered record of what each step of a real discovery required. We map each step to present-day equipment and ask how a laboratory should be configured to carry out the sequence.

REEF (Reconfigurable Experimental Execution Framework) is a simulator for these decisions.
\begin{itemize}
\item \textbf{Inputs.} An equipment catalogue of 576 records, 22 service workflows that divide experiments into stages with alternative equipment options, and an ordered sequence of experiments with sample counts.
\item \textbf{Laboratory model.} A configuration fixes which equipment is installed, which option implements each stage, the route that material takes between stages and the rule for releasing a batch. Stages that use the same instrument share its queue.
\item \textbf{Simulation.} The simulator runs each configuration in 15-minute steps with staff shifts, batch sizes, failures and transition delays, and reports when each experiment finishes.
\item \textbf{Policies.} At each step REEF compares ways of obtaining the required capabilities: install everything in advance, install equipment as needed, or keep a fixed core and move mobile modules in and out. A change is worthwhile only if the experiment finishes sooner than with the best available alternative.
\item \textbf{Planner.} The same model sizes equipment fleets and lays out rooms for recurring service demand. It runs in a browser at \url{https://reef.sbx.technology}.
\end{itemize}

Applying REEF to the iPS and CRISPR traces gives four results.
\begin{itemize}
\item \textbf{Mobility against incremental installation.} With two-hour moves, a laboratory with a fixed core and mobile modules finished 70 and 96 days earlier than one that installed equipment as each experiment required. With 48-hour moves it lost 29 days on iPS and saved 25 on CRISPR (Sections 6 and 9).
\item \textbf{The value of foresight.} Installing every instrument in advance was fastest, but only because the whole sequence was known beforehand. When later experiments were replaced by unplanned ones, mobility overtook it (Section 7).
\item \textbf{Sharing.} Two programmes sharing one full inventory finished 84 days sooner than in separate laboratories. Sizing the shared inventory to the larger programme alone delayed them by 122 days (Section 8).
\item \textbf{Control flow alone.} Changing only the batch-release rule shortened a service project by 90 days without moving any equipment (Section 9.2).
\end{itemize}

REEF compares elapsed times for specified workloads and leaves the scientific value of each observation to the investigator. A supplementary study uses a public peanut dataset (case 232) to show a second limit an AI scientist must recognise: a laboratory can perform every requested measurement and still be unable to answer the question (Supplementary Sections S1--S7). A laboratory that reconfigures itself is also a step towards recursive self-improvement in physical AI, in which capabilities gained in one cycle enable better experiments in the next (Section~\ref{sec:rsi}).

\section{Representing experimental capabilities in REEF}

\subsection{From instrument control to configuration decisions}
REEF represents a laboratory by the experimental routes its equipment can support and the time required to switch between them. Earlier simulations examined pathology staffing~\cite{path} and the organisation of sequencing platforms~\cite{lay}.

The relevant comparison for REEF spans an entire sequence of experiments. Reconfigurable manufacturing already treats capacity and function as design variables~\cite{koren}, and the SiLA 2 Manager addresses laboratory device integration~\cite{sila}. REEF records the equipment each route requires, which modules enter or leave the active area and when transition delays reverse the ranking of policies. Self-driving laboratories typically optimise experiments on a fixed platform, and flexible job-shop scheduling assigns operations to a fixed set of machines. REEF instead treats the set of machines, the routes between them and the batch-release rules as decisions that change along a discovery. It sends no instrument commands. A listed interface indicates a possible control path but cannot establish whether a robot can load the device.

\subsection{One representation for three decisions}
\begin{figure}[htbp]
\centering
\includegraphics[width=.97\linewidth]{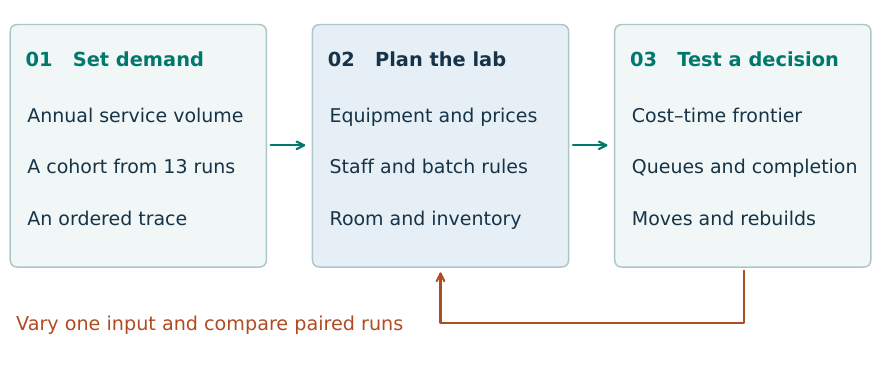}
\caption{A single equipment model supports decisions at three time scales. Annual demand determines fleet size, a finite cohort tests project completion and a discovery trace tests successive configuration changes. Arrows show data flow through a user-directed comparison.}
\label{fig:2}
\end{figure}

A line can have adequate capacity yet fail to fit the room, or fit the room yet miss a deadline. The planner resolves shared stage definitions and looks up each instrument by identifier. A candidate carries its stage choices, unit counts and expected batch fills into both placement and simulation.

The scheduling problem determines which simulation engine REEF uses. The single-line engine tests a fixed fleet under a cohort or a stream of arrivals. A second scheduler handles simultaneous experiments that compete for units and staff. The trace engine can call the single-line model repeatedly, charging for each transition. We identify the engine for each comparison because its event indexing and clock affect numerical results.

The browser and command line share the same model code. Scenario links specify the workflow, station choices, volume, staffing and view.

\section{What the equipment catalogue can establish}
\subsection{Equipment provenance and workflow coverage}
Only 81 of the 576 catalogue records appear directly in the 22 service workflows. The catalogue includes support items and analytical instruments under 138 distinct maker labels. Of these records, 120 carry indicative price bands and 524 link to an external inventory~\cite{inventory}. Counting shared stages each time they appear gives 145 stage occurrences and 433 option occurrences, including nine skip entries.

Two stages can compete for an instrument when they refer to the same equipment identifier. A workflow orders the stages, and each option specifies equipment, batch capacity, hands-on and run times, and consumables or an external service. Of 433 option occurrences, 427 carry the label \emph{estimate}, four \emph{method} and two \emph{derived}. These labels describe records. Individual parameters may still be estimates.

\begin{table}[htbp]
\centering\small
\caption{Only 42 of the 81 directly referenced records list a software control interface. The service column is a subset of the catalogue and rows overlap. The integration cost item has no footprint. Published dimensions carry a source label without independent verification.}
\label{tab:1}
\begin{tabular}{lrr}
\toprule
Record attribute & Entire catalogue & Directly referenced by services\\
\midrule
Distinct identifiers & 576 & 81\\
Indicative price band & 120 & 81\\
Nonzero width and depth & 453 & 80\\
Dimension status marked published & 189 & 58\\
Listed software control interface & 253 & 42\\
\bottomrule
\end{tabular}
\end{table}

A listed interface alone cannot establish that a stage is automated. REEF classifies a device as callable if its record lists an open driver, a vendor development kit or a remote programming interface. A callable stage must have at least one active device and all active devices must be callable. Passive equipment is excluded. For dimensions listed in both inventories, REEF prefers published values over estimates, and imported records in a tie.
\subsection{From annual demand to instrument counts}
Demand, capacity and waiting limits determine expected batch fill. For annual volume $V$, REEF assumes 48 working weeks and weekly demand $q=V/48$. For effective batch capacity $B_s$ and a planning wait $w$ in days, expected fill at station $s$ is
\[
 f_s=\max\{1,\min[B_s,\max(qw/7,q/5)]\}.
\]
The weekday delivery floor prevents the model from assuming a continuous trickle of arrivals. If $u_j$ denotes the summed minutes of machine $j$ per sample across stages, the ordinary automatic sizing rule assigns at least one unit and uses
\[
 n_j=\max\left(1,\left\lceil\frac{q u_j}{0.85\,(0.75)(7)(24)(60)}\right\rceil\right).
\]
A fleet sized for average demand can still develop queues during bursts or faults. The factors 0.85 and 0.75 represent a loading margin and assumed uptime, respectively. Storage and long occupancy have additional capacity rules. A candidate must cover weekly demand and fit the staff hours available.

\section{How REEF estimates completion time}
\subsection{Resource constraints and control flow}
A route that looks efficient at annual demand can still leave an individual project waiting. For the service study in Section S2, REEF enumerates non-skip stage combinations, rejects encoded incompatibilities and scores feasible lines by $C-10^9 A$, where $C$ is estimated dollars per sample and $A$ is the fraction of in-house stages whose active equipment all has a listed driver, SDK or remote API. The score prioritises software control. At equal control, the cheaper line wins. Outsourcing can change the denominator. We therefore report the selected stages explicitly. The spatial planner then places units along walls and on benches using footprints and clearance rules. The layout is a candidate for inspection, with no guarantee of optimality or engineering compliance.

Batch size and time in the queue jointly determine when work becomes eligible for service. Material transfers appear as transitions between stage queues. The simulator advances in 15-minute intervals. For queue length $Q_s$, oldest waiting time $a_s$ and release limit $w'$,
\[
 R_s=\mathbf{1}\{Q_s>0\}\,\mathbf{1}\{Q_s\geq\operatorname{round}(f_s)\ \text{or}\ a_s\geq w'\}.
\]
An eligible batch may still wait for staff, a shift or a working instrument. Downstream stages receive priority. Failures can return work to a queue. The model assumes class-specific outages and option-dependent failure probabilities. For example, sequencers have nominal mean intervals of 90 days between faults and three days for repair. These values are scenarios. In the release experiment we change $w'$ while holding $f_s$ and the fleet fixed.

\subsection{Reconstructing two discovery trajectories}
The reconstructed trajectories preserve the order of scientific work while substituting modern experimental campaigns. We use two ordered reconstructions from the Discovery Engine notebooks~\cite{ips,dou,char}. The first represents nine experiments on the path to induced pluripotent stem (iPS) cells. The second serialises twelve experiments from two paths to CRISPR-Cas9. The sequence and sample counts are fixed. Historical dates, laboratory inventories and actual durations are outside the model.

Each campaign starts on a fresh calendar with a single arrival at 09:00 on day zero. The iPS campaign sizes are 48, 12, 96, 60, 200, 200, 120, 120 and 300. The CRISPR sizes are 48, 48, 24, 24, 24, 24, 48, 24, 48, 48, 48 and 96. Each uses two staff, eight-hour weekday shifts, a nominal seven-day release limit and at most two units per equipment identifier. The simulation horizon doubles from 26 weeks up to 208 weeks if required. We add elapsed times across campaigns, so a change ending on Friday does not shift the next start into a weekend.

\subsection{Pairing and estimands}
Pairing policies within each seed lets us compare their responses to common random events. Unless otherwise stated we use seeds 101--130, adding $1009k$ at zero-based campaign index $k$. Random draws are keyed to events such as a unit outage or a stage's batch number. Routes that differ can consume different events. We compute each time difference within seed, then take the median. Reported 10th and 90th percentiles use linear interpolation between ordered runs. They describe simulation variability conditional on the inputs, without accounting for uncertainty in those inputs.

\section{What alternatives does the laboratory have?}
\subsection{Three policies for the same sequence of experiments}
The cost of adapting to a new experiment depends on what the laboratory installed before the programme began. For each campaign REEF considers a manual preset, an automated preset and a route assembled from available options by minimising hands-on plus run time per batch place at each stage. For each candidate it simulates completion. The choice uses realised times for the current seed, giving the planner information an operator would not have. The rule compares current campaign times, including applicable change delays. It does not optimise the remaining sequence. The rule is therefore a myopic baseline with hindsight within each campaign. Rolling-horizon or learned policies would face less information and plan further ahead.

\paragraph{Preinstalled.} Installing all planned models in advance removes change delays. The starting inventory combines the automated and stage-selected equipment sets for the whole sequence. This requires knowing every experiment in advance, so it serves as a foresight benchmark rather than a policy open to a laboratory that is still discovering.

\paragraph{Incremental fixed.} The laboratory starts with the first campaign's set and retains every subsequent addition. When $m$ model identifiers are missing, it can use available alternatives or add the missing set at a cost of $b(10+2m)$ days. The reference multiplier is $b=1$.

\paragraph{Mobile.} The laboratory installs the planned fixed core in advance and draws mobile models from a pool as needed. We assume that eligible modules move, dock and recalibrate autonomously. If $S_k$ is the mobile set after decision $k$, movement takes $h|S_k\mathbin{\triangle}S_{k-1}|/24$ days, starting from an empty set. Here $h$ includes transport, docking and recalibration. Moves are serial, and we charge no final return to storage. The model counts each distinct model once in the set, even when a campaign can use two copies. A manual fallback can leave the previous set in place.

\subsection{Controlling for route choice}
Restricting the routes available after a rebuild can favour mobility even when rebuilding is free. Under a restricted rule, a newly rebuilt laboratory uses the automated preset, whereas one already equipped can also consider the stage-selected route. Under the full rule, which we use throughout, the rebuilt laboratory can also consider that route and manual fallback. We report the restricted rule as a sensitivity analysis. Appendix~\ref{app:selection} gives the decision rule and a worked example.

\begin{table}[htbp]
\centering\small
\caption{Preinstallation finished first on both traces, while mobility reduced the peak number of active models. Entries are medians over 30 seeds at reference settings. Peak counts exclude parked modules, hand tools and enclosures. Component medians and differences of marginal medians need not equal paired results.}
\label{tab:2}
\begin{tabular}{lrrrr}
\toprule
&\multicolumn{2}{c}{iPS cells}&\multicolumn{2}{c}{CRISPR}\\
\cmidrule(lr){2-3}\cmidrule(lr){4-5}
Policy & Days & Peak IDs & Days & Peak IDs\\
\midrule
Preinstalled & 1525.92 & 25 & 181.64 & 22\\
Incremental, restricted routes & 1604.40 & 23 & 309.13 & 22\\
Incremental, full routes & 1604.40 & 23 & 278.58 & 22\\
Mobile, two hours per move & 1530.84 & 18 & 184.72 & 17\\
\bottomrule
\end{tabular}
\end{table}

With instantaneous moves, mobile and preinstalled laboratories tied in all 60 trace--seed pairs. At two hours per move, the mobile laboratory made a median of 59 moves on iPS and 37 on CRISPR. Preinstallation saved 4.92 and 3.08 days, respectively. Mobility reduced the active equipment set but still required access to the parked inventory.

\section{When does moving equipment save time?}
Two-hour moves saved a median of 70 days on iPS and 96 days on CRISPR relative to incremental installation at the reference rebuild cost. For each seed $i$, we define the time saved by the mobile policy as
\[
 \Delta_i(b,h)=T_{\mathrm{incremental},i}(b)-T_{\mathrm{mobile},i}(h).
\]
We vary rebuild and move times independently across the grid. For a given trace and seed, each fixed run supplies a row and each mobile run a column. Because cells share simulations, the paired contrasts are statistically dependent. All component campaigns finished within their horizons.

\begin{figure}[htbp]
\centering
\includegraphics[width=.98\linewidth]{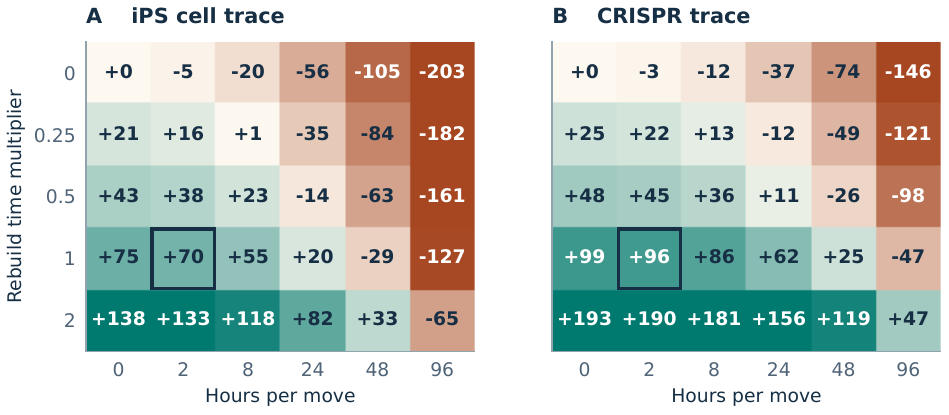}
\caption{At the reference rebuild cost, 48-hour moves favour fixed equipment on iPS and mobility on CRISPR. Cells give rounded median paired days saved over incremental installation with full route choice. Positive values favour mobility. Boxes mark the reference setting. The grid brackets reversals without assuming a constant route between tested values.}
\label{fig:3}
\end{figure}

\subsection{Sensitivity to transport, docking and recalibration}
At 48 hours per move, the faster policy depends on the discovery trajectory. At $b=1$ and $h=2$, the median paired advantage was 70.08 days on iPS (10th--90th percentiles 58.52--82.08) and 95.63 on CRISPR (81.82--104.93). At 24 hours, mobile finished earlier in 27 of 30 iPS runs and all 30 CRISPR runs. At 48 hours mobile lost all 30 iPS comparisons (median $-29.38$ days) and won all 30 CRISPR comparisons ($+24.71$ days). At 96 hours it lost all 60 comparisons.

Even with unchanged hardware, a slower move can alter the route. On iPS, median moves fell from 59 at two hours to 49 at 24 hours. A calculation that simply multiplies the initial move count by a new duration misses that response.

\subsection{How the fixed laboratory chooses a route}
Full route choice reduced the median advantage of mobility on CRISPR from 126.21 days under the restricted rule to 95.63 days. With free rebuilding and two-hour moves, the restricted rule favoured mobility by 40.55 days, whereas the full rule favoured fixed equipment by 3.08 days. Route choice alone reversed the conclusion.

Advance knowledge of the fixed core also favours the mobile policy. The incremental laboratory knows only the first campaign at installation. Paired differences include both assumptions. The preinstalled policy in Table~\ref{tab:2} provides a benchmark for the value of having equipment ready.

\section{What if the next experiment changes?}
\subsection{Testing a chosen route on independent random draws}
Mobility retained its advantage over incremental installation on independent replays of the planned trajectories. Selecting the faster simulated route and reporting its time on the same random events can favour a lucky choice. We froze the selected routes and transitions, then replayed each campaign with its seed increased by 50,000. The replay is a test of sensitivity to new stochastic events, with no access to the replay seed at selection. It retains the model's knowledge of the current campaign and its assumed equipment availability.

Mobile won all 30 replays on each planned sequence. The median incremental-minus-mobile difference was 82.08 days on iPS (10th--90th percentiles 71.08--113.68) and 96.02 on CRISPR (82.92--100.99). These estimates differ from the paired results of Section 6 because timings and failure histories changed. They do not measure the effect of learning a policy from historical observations.

\subsection{Stress test with unplanned work}
A laboratory equipped for the entire plan can lose its advantage when the plan changes. The fixed laboratory installs the entire planned sequence and the mobile laboratory installs its non-mobile core. For each position after the first we independently substitute a workflow drawn uniformly with replacement from the service library with probability $p$. We use the workflow's typical demand, falling back to 96 samples, and seed $i+5000$ for the replacement pattern. Both laboratories receive the same realised sequence. We replay selected routes on new seeds as above.

\begin{figure}[htbp]
\centering
\includegraphics[width=.96\linewidth]{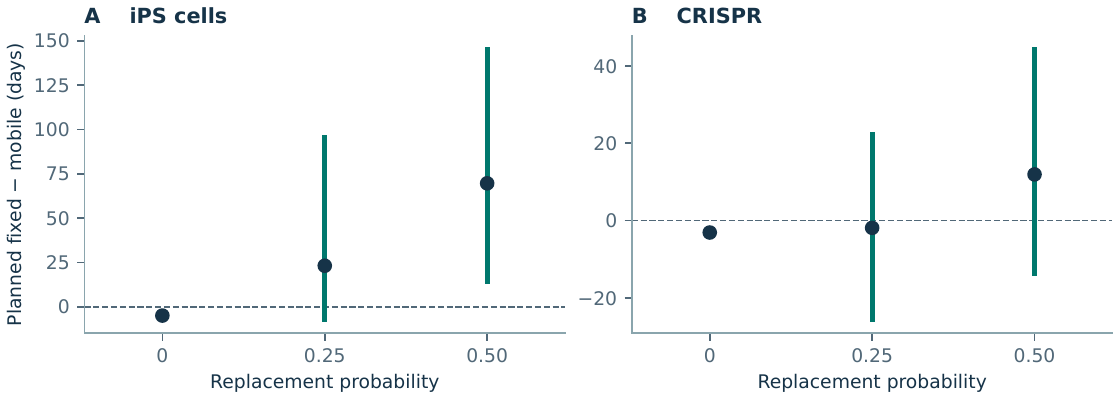}
\caption{The mobile laboratory finished ahead of the preinstalled laboratory more often as the probability of replacing a planned experiment rose from 0.25 to 0.50. Points show median days saved and bars the 10th--90th percentiles across 30 paired replays. Here the comparator is the preinstalled laboratory, whereas Figure~\ref{fig:3} uses incremental installation.}
\label{fig:4}
\end{figure}

Unexpected work favoured mobility more often on the iPS path than on the CRISPR path. At $p=0.25$, mobile won 20 of 30 iPS comparisons and 14 of 30 CRISPR comparisons. At $p=0.5$ it won 28 and 19, respectively. A changed sequence can require a new fixed installation even for the mobile laboratory. Its rebuild branch then uses the automated preset. The fixed comparator keeps full route choice. These are policy comparisons under synthetic workload changes. Replacements can violate biological dependencies and change total work, so we interpret only within-sequence differences.

\section{Can two discovery programmes share one laboratory?}
Sharing the same inventory and staff across two simulated programmes shortened their combined schedule by a median of 84 days, but cutting the inventory reversed the gain. In this comparison each campaign is released once its prerequisites are complete. We retain the eight dependency edges in the iPS notebook and eleven in the combined CRISPR trace. In the iPS example, campaigns 7 and 8 can proceed independently of the chain from 1 to 6. Campaign 9 waits for 6, 7 and 8. The two programmes share no precedence constraints.

\subsection{A controlled comparison of inventory and access}
Three inventory arrangements separate the effect of sharing equipment and staff from the effect of buying fewer units. We select the automated preset for every campaign and cap each campaign's demand at two copies per model. Within a programme, take the maximum requested count of each model across campaigns. Let $n_{aj}$ be this maximum for programme $a$ and model $j$. All use the joint scheduler.

\paragraph{Separate.} Each programme has exclusive access to its equipment and two operators. The institute finishes at the later of the two programme completions.

\paragraph{Full pool.} Pooling opens the full inventory and all four operators to both programmes. Each model has $\sum_a n_{aj}$ units, retaining the combined investment of separate laboratories.

\paragraph{Reduced pool.} Sizing to the larger individual requirement removes duplicate capacity but ignores simultaneous demand. Four operators share $\max_a n_{aj}$ units of each model.

This comparison measures the effect of shared access to equipment and staff under zero transport and changeover times. Root campaigns enter at 09:00. Successors enter after their predecessors finish. Both pooled arrangements prioritise downstream work, then experiments served fewer times. All 90 arrangements finished inside the 4,000-day horizon. Costs use catalogue midpoints. Unit totals include support items in the planner inventory.

\begin{table}[htbp]
\centering\small
\caption{Pooling 63 units saved time, whereas pooling 49 lowered capital cost and delayed completion. Entries give median makespan and median paired change from separate programmes for seeds 101--130. Matching model and unit identifiers share outage streams even in separate schedules.}
\label{tab:3}
\begin{tabular}{lrrrr}
\toprule
Arrangement & Units & Capital (USD M) & Days & Paired change (days)\\
\midrule
Separate & 63 & 7.556 & 904.67 & 0.00\\
Full pool & 63 & 7.556 & 826.17 & $-84.00$\\
Reduced pool & 49 & 6.790 & 1029.17 & $+122.01$\\
\bottomrule
\end{tabular}
\end{table}

Even with all 63 units available, pooling occasionally delayed completion. The 10th--90th percentile interval for the paired change spans $-127.7$ to $+30.1$ days. The reduced pool cut the capital estimate by USD 765,500, with a paired delay of 25.9 to 160.4 days over the same percentiles. Comparing only separate laboratories and the reduced pool would confound sharing with capacity reduction.

\section{Which findings persist across simulations?}
\subsection{Does the ranking depend on the random draws?}
Changing the random draws preserved the ranking of mobility and incremental installation on each path. We ran the planned trajectories again with seeds 301--330, keeping the reference rebuild penalty and full route choice. Route selection was rerun for each new draw. For the replacement tests below, the frozen-route procedure of Section 7 was also rerun.

\begin{table}[htbp]
\centering\small
\caption{Seeds 301--330 preserved the opposite effects of 48-hour moves on the two trajectories. Days saved are median paired differences between incremental installation and mobility. A win means that mobility finished earlier. Each comparison uses 30 seeds per trajectory.}
\label{tab:4}
\begin{tabular}{@{}lrrrr@{}}
\toprule
&&\multicolumn{2}{c}{Median days saved}&Wins\\
\cmidrule(lr){3-4}\cmidrule(lr){5-5}
Programme & Hours per move & Seeds 101--130 & Seeds 301--330 & Seeds 301--330\\
\midrule
iPS & 2 & 70.08 & 70.08 & 30/30\\
CRISPR & 2 & 95.63 & 97.56 & 30/30\\
iPS & 48 & $-29.38$ & $-30.88$ & 0/30\\
CRISPR & 48 & 24.71 & 26.64 & 30/30\\
\bottomrule
\end{tabular}
\end{table}

Preinstallation finished ahead of mobility in every run with seeds 301--330 on the planned sequences at both movement durations. This check tests sensitivity to stochastic events under the same model. The two reconstructions, equipment assignments and assumptions about installation and movement remain unchanged. Additional random draws cannot establish whether the assumed delays describe a particular laboratory.

Unexpected work produced less stable rankings. With a replacement probability of 0.25, mobility beat preinstallation on CRISPR in 14 of 30 replays with seeds 101--130 and 19 of 30 with seeds 301--330. At 0.50, it won 19 of 30 with both seed sets. The new seeds changed the replacement workflows as well as the simulated events. These runs give no reliable replacement threshold for switching policies.

Pooling preserved the direction of its median effect, although the size changed. Sharing all 63 units saved 84 days with seeds 101--130 and 57.99 days with seeds 301--330. Reducing the pool to 49 units delayed completion by 122.01 and 129.00 days, respectively.

\subsection{When can scheduling shorten a project?}
Changing a release rule shortened completion time in both sets of simulations without moving equipment. In a separate service simulation, we held equipment, staffing and target batch sizes fixed. Changing only the maximum wait for a partial batch from fourteen days to one saved a median of 90.47 days across 30 paired runs of a small two-line project (Table~\ref{tab:s3}). With seeds 301--330 the saving was 90.00 days. The delay accumulated at successive stations. Under continuous arrivals, the shorter limit also increased the median number of batch starts by a factor of 3.51 (Table~\ref{tab:s4}).

A release rule can shorten the wait for a partial batch. It cannot supply an instrument that a new measurement requires. Conversely, installing an additional instrument need not help a queue that is waiting for samples. The service study and the discovery trajectories use different workloads. Their time savings cannot be compared directly or added together.

\section{Why the policies change rank}
\subsection{Separating the time spent moving from the time spent working}
A laboratory can spend longer changing equipment and still finish earlier. To identify why, we separate each paired difference into the time spent on changes ($C$) and the time spent running campaigns ($W$). The latter includes waiting, outages and reruns. For the incremental fixed ($F$) and mobile ($M$) policies,
\[
 \Delta_i=(C_{F,i}-C_{M,i})+(W_{F,i}-W_{M,i}).
\]
Mean paired savings in work and change time add exactly to the mean total saving before rounding. Section 6 reports medians of paired totals. Both summaries use the same 30 seeds per condition, the full fixed route set and $b=1$.

\begin{table}[htbp]
\centering
\caption{At 48 hours per move, only CRISPR saved enough work time to offset slower changes. Each row averages 30 paired differences in days between incremental installation and mobility. Negative values indicate additional days for the mobile policy.}
\label{tab:5}
\begin{tabular}{@{}lrrrr@{}}
\toprule
Programme & Hours per move & Change & Work & Total\\
\midrule
iPS & 2 & 60.68 & 8.98 & 69.66\\
CRISPR & 2 & 65.85 & 26.88 & 92.73\\
iPS & 48 & $-32.40$ & 2.00 & $-30.40$\\
CRISPR & 48 & $-5.07$ & 26.88 & 21.81\\
\bottomrule
\end{tabular}
\end{table}

At two hours per move, avoiding the delays of incremental installation accounts for most of the mean saving on both trajectories. At 48 hours, changes cost the mobile laboratory more time on both. On CRISPR the selected routes still saved 26.88 days of work on average, enough to offset the additional 5.07 days of change time. On iPS the two days saved during campaigns could not offset 32.40 additional days of change time.

The decomposition accounts for elapsed time but cannot isolate a causal effect of transport at fixed routes. A higher movement cost can change the route selected, as the iPS results illustrate. On CRISPR, restricting the routes available immediately after rebuilding inflated the median advantage of mobility by about a third. An evaluation of mobile hardware should therefore report the alternatives available to the fixed laboratory.

\subsection{The value of equipment already in place}
When the same routes are immediately available, moving equipment only adds time. The mobile policy can reduce the set of models occupying the active floor, but still requires access to parked instruments. Another programme might use them during idle periods. Estimating that benefit would require modelling competition for mobile units and their transport together.

A schedule change is most promising when a laboratory spends much of its time waiting to fill batches. The fraction of batches released by timeout provides a practical diagnostic. If this fraction is near zero, the gains in Table~\ref{tab:s3} do not apply.

\section{What would a physical laboratory have to demonstrate?}
A physical laboratory must verify readiness before assigning work to a moved module. Each module must finish outstanding work, disconnect, move to a free position, dock and pass a readiness check. Failure would change the available routes. REEF models elapsed time and assumes success. It neither plans robot trajectories nor certifies readiness.

\subsection{What would validate the model?}
The simulations test internal consistency and sensitivity, leaving predictive accuracy in a working facility open. Both traces were chosen deliberately, and their modern equipment mappings are assumptions. An operator may know less about the future than either simulated policy, and the nominally mobile pool may contain devices requiring plumbing, isolation or requalification. Footprint sums omit storage and duplicate units. The room diagrams use physical copies but omit validation of utilities, contamination control and robot access. Neither quantity supports a claim about savings in total building area.

Prospective validation should test whether REEF ranks policies correctly on a held-out period. Fit parameters on earlier logs and freeze them before testing. Record queue entry, eligibility, start, completion, downtime and reruns. Time disconnection, transport, qualification and return to service separately. Compare absolute errors in median and 90th-percentile completion times, interval calibration and the ranking of release policies. Independent-seed replay tests route selection only within the simulator.

\subsection{Could a laboratory improve its own ability to experiment?}\label{sec:rsi}
Choosing a new configuration leaves the selection rule unchanged. A stronger test would let a system use its execution records to revise delay estimates, change its allocation policy and propose new capabilities for subsequent experiments. An independent evaluation would compare the revised system with a frozen version on unseen programmes under equal resource budgets.

Recursive self-improvement in physical AI would require a capability gained in one cycle to enable experiments that improve subsequent cycles. The gains would need to persist beyond a single reduction in turnaround time. A suitable evaluation would track the ability to complete previously infeasible measurements, the quality of the resulting evidence and the human intervention required. REEF provides a way to compare candidate policies. The present experiments do not test such a learning process.

\section{Conclusion}
An AI scientist that runs a full discovery cycle must decide how its laboratory changes along with its experiments. The value of each change depends on what the existing equipment can do before the new configuration is ready. On the planned trajectories, installing every instrument in advance was faster. Under unexpected demand, that advantage could disappear. REEF makes these alternatives explicit at each transition. The next test is whether their simulated ranking predicts which configuration delivers an informative observation sooner in a working laboratory.

\section{Code and data availability}
REEF and everything needed to reproduce this paper are available at \url{https://reef.sbx.technology}. The site hosts the interactive simulator, the equipment catalogue, the workflow definitions, the run records for all comparisons and the scripts that replay each policy comparison, the service designs and the runs with seeds 301--330. The supplementary count analysis uses a derived count matrix built from the public accessions in~\cite{ena}. Raw FASTQ files remain at the archive.

\subsection{Verification and interpretation}
Consistent with the reporting aims of the STRESS guidelines~\cite{stress}, we distinguish verification from empirical validation. Automated checks verify catalogue references, option counts and price coverage for directly referenced equipment. The simulation tests cover resource contention, sample accounting and interventions at the start and beyond the end of a run. A zero-cost movement control checks the fully planned and mobile routes at every seed on the planned traces. The public-data checks start from the supplied counts and reverse species labels to check the tails.

The interactive display uses six seeds that differ from those in the paper. We interpolate quantiles across seeds. Within each continuous run, the simulator takes the first turnaround time reaching the specified fraction of completed samples. The stored-results viewer uses nearest ranks. Distinct equipment choices can coincide on the plotted cost--time frontier.

\section*{Acknowledgements}
Part of this work was funded by the AI for Science grant received by Sucheendra K. Palaniappan. We acknowledge Di Hu's MIT-licensed instrument inventory~\cite{inventory}, including interface and dimensional records for 524 entries and catalogue fields for 456 of them.

\clearpage
\appendix
\section{Configuration selection and state transitions}\label{app:selection}
REEF chooses the route with the shortest simulated completion time for the current campaign, including the time to change configurations. The discovery model in Sections 5--7 repeats this decision at each campaign boundary. The service planner in Section S2 selects equipment for recurring demand.

\subsection{Inventory, candidate generation and local ranking}
A route choice depends on the equipment already in place. Let $F_k$ denote the set of fixed equipment models available before campaign $k$, and $M_k$ the mobile models currently in place. In the incremental fixed laboratory $M_k$ is empty. For each workflow, REEF forms a requirement set by taking the union of the models in the automated preset and those in a stage-by-stage route with access to the full catalogue. Hand tools and enclosures are excluded from this set. The union can include equipment that the chosen route ultimately leaves idle.

The local rule ranks manual options and available in-house options by time per batch place. Required modules must be present for non-manual options. For option $j$ the score is
\[
 d_j = \frac{H_j+U_j}{\max(1,B_j)},
\]
where $H_j$ and $U_j$ are hands-on and instrument minutes per batch and $B_j$ is nominal batch capacity. A tie favours the higher automation tier. If no option qualifies, the implementation falls back to the first catalogue option. This local ranking ignores queues, shared equipment and partial batches. REEF therefore simulates the resulting route alongside the other candidates.

\subsection{Selection rule and state update}
The simulator adds installation and movement time to the duration of each candidate route. For candidate $r$, let $A_r$ be the fixed models added and $S_r$ the proposed mobile set. The simulator compares the following total durations in days, using the campaign seed $u_k$ and sample count $n_k$:
\[
 J_k(r)=T_k(r,n_k,u_k)+
 \mathbf{1}_{|A_r|>0}\,b(10+2|A_r|)
 +\frac{h}{24}\,|M_k\mathbin{\triangle}S_r|.
\]
Here $T_k$ is time from arrival to the final completion. Each model entering or leaving incurs $h$ hours for assumed autonomous transport, docking and recalibration. The simulator does not calculate paths, coordinate vehicles or verify docking. The selected route updates the state to $(F_k\cup A_r,S_r)$. The rule minimises $J_k$ over the candidates considered at step $k$. It makes no reservation for a future campaign. Section 7 tests the resulting choices on fresh random draws.

\subsection{A worked transition from the iPS trace}
On the second iPS campaign the mobile laboratory finishes earlier despite moving ten modules. For seed 101, this campaign uses seed $101+1009=1110$. The incremental laboratory lacks six models, so adding all six would incur 22 days before processing. REEF chooses a route using available resources and staff instead. Each move takes two hours.
\begin{center}\small
\begin{tabular}{@{}lrrr@{}}
\toprule
Second campaign & Change (days) & Work (days) & Total (days)\\
\midrule
Incremental fixed & 0.00 & 73.17 & 73.17\\
Mobile & 0.83 & 66.29 & 67.13\\
\bottomrule
\end{tabular}
\end{center}
The faster route saves 6.04 days after accounting for movement. Totals use unrounded values. Table~\ref{tab:2} aggregates complete trajectories across seeds.
\clearpage
\renewcommand{\thesection}{S\arabic{section}}
\renewcommand{\theHsection}{supp.\arabic{section}}
\setcounter{section}{0}
\setcounter{figure}{0}\renewcommand{\thefigure}{S\arabic{figure}}\renewcommand{\theHfigure}{S\arabic{figure}}
\setcounter{table}{0}\renewcommand{\thetable}{S\arabic{table}}\renewcommand{\theHtable}{S\arabic{table}}
\begin{center}
{\Large\bfseries Supplementary Material\par}\vspace{4pt}
{\large Service design, scheduling and the limits of inference\par}
\end{center}
\vspace{6pt}
\section{Can a laboratory answer the proposed question?}
A laboratory may be able to perform every requested measurement and still lack the comparison needed to answer the question. We screened 270 entries from a snapshot of \emph{Genome Gazing}~\cite{atlas}. The editorial screen yielded 57 provisional service matches, 62 specialist gaps, 18 analysis-first cases and 133 cases awaiting review. These counts describe the screen and do not estimate scientific feasibility.

\subsection{Separating measurement from inference}
The catalogue records the gap between the proposed measurement and the inference it would support. It shows the original question alongside the assigned services and remaining limitations. Assignments reflect editorial judgements based on titles and selected summaries. We did not independently assess agreement between reviewers.

The peanut records in case 232 define a workload even though they cannot resolve parental origin. Section S4 examines what the counts identify. Sections S5--S7 examine service times. Three cases also use synthetic comparisons. Case 152 tests sparse events and assignment, case 88 tests matched differences, and case 232 links two services to a single comparison. The synthetic reciprocal crosses and the archived peanut records appear in separate views. No synthetic observation enters the count analysis.

\begin{figure}[htbp]
\centering
\includegraphics[width=1.0\linewidth]{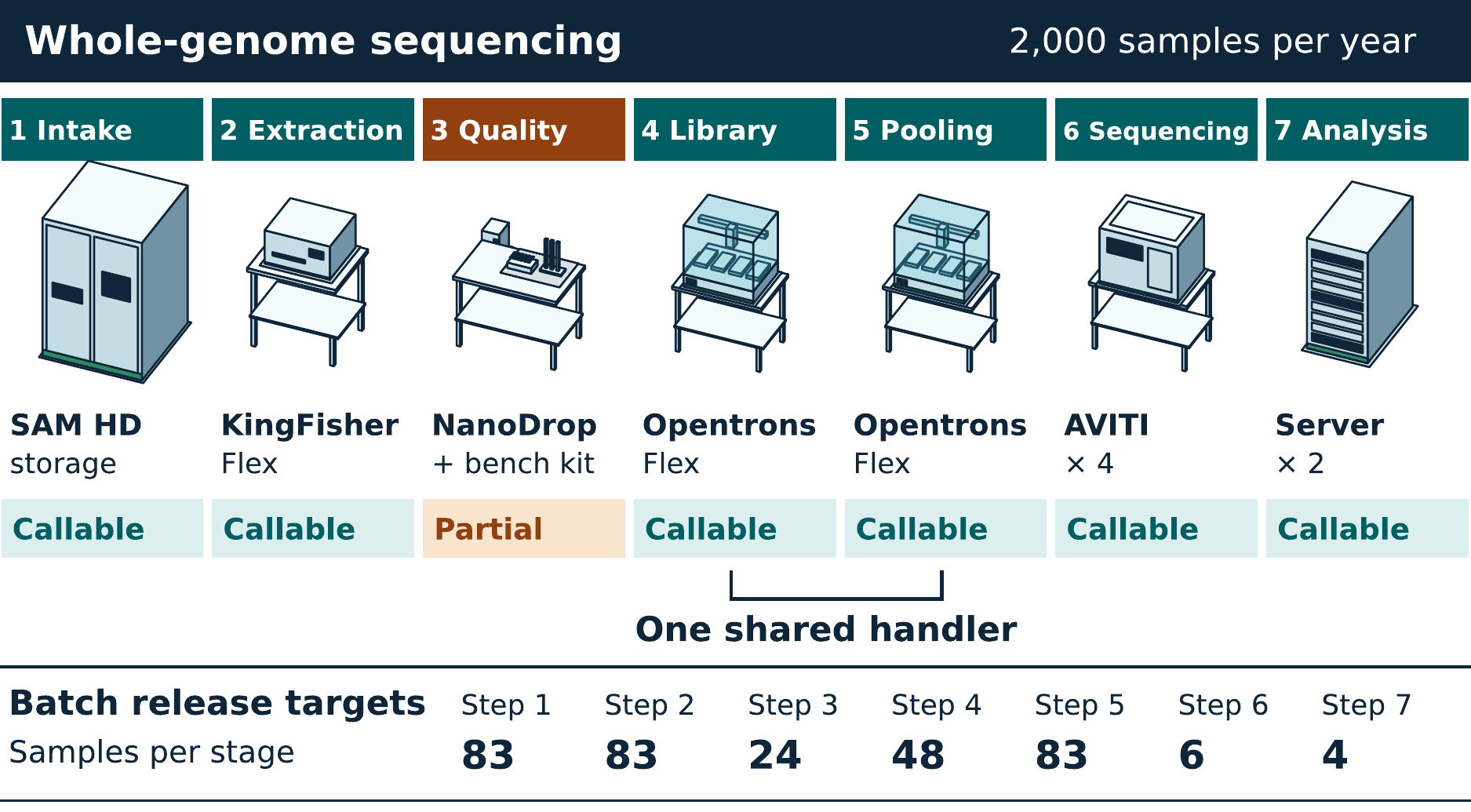}
\caption{Library preparation (stage 4) and pooling (stage 5) share one Opentrons Flex in the case 232 DNA line. REEF renders the saved plan using its equipment drawings. Callable means that all active devices at a stage have a listed software interface. Quality control still requires manual work. Numbers below the line show target batch sizes before the waiting limit applies.}
\label{fig:s1}
\end{figure}

The room and schedule can vary independently of the biological comparison. The interactive simulator exposes both choices and the procurement objectives examined in Section S2.

\section{Trading off cost, time and software control}
The cheapest pair of service lines differed from both the fastest planned pair and the pair with the most software control. Study SRP102938~\cite{ena} supplies one diploid hybrid DNA run and twelve single-end leaf RNA runs across two progenitor species, their diploid hybrid and a first tetraploid generation. We map one run to one service slot. Only the numbers and types of runs enter the simulator. The archival reanalysis itself requires no new instruments.

Both designs selected for software control have six callable stages out of seven. After compatibility filtering, REEF assessed 3,456 DNA and 3,840 RNA combinations. We sized separate whole-genome and bulk RNA lines at 2,000 samples per year each, with one operator per line, eight-hour weekday shifts, labour at USD 60 per hour, five-year depreciation and annual service at 10\% of capital.

\subsection{Constructing the Pareto frontiers}
Annual demand spreads equipment costs across samples~\cite{cost}. With capital $K$, write-off period $Y$, annual service fraction $s$ and annual demand $V$, the model adds $K(1/Y+s)/V$ to labour, consumables and external services per sample. Its planning time adds the longest expected in-house fill delay to the sum of in-house occupancy times and external service delays. This screening score cannot represent serial queues. The simulator resolves those separately.

A design lies on the frontier if no feasible alternative improves one objective without worsening the other. We merge ties at six decimals. In addition to minimising cost, REEF minimises $10^6$ times planning days plus cost, or prioritises control as described above. We select DNA and RNA lines independently for each objective, without optimising joint completion time.

\begin{figure}[htbp]
\centering
\includegraphics[width=.88\linewidth]{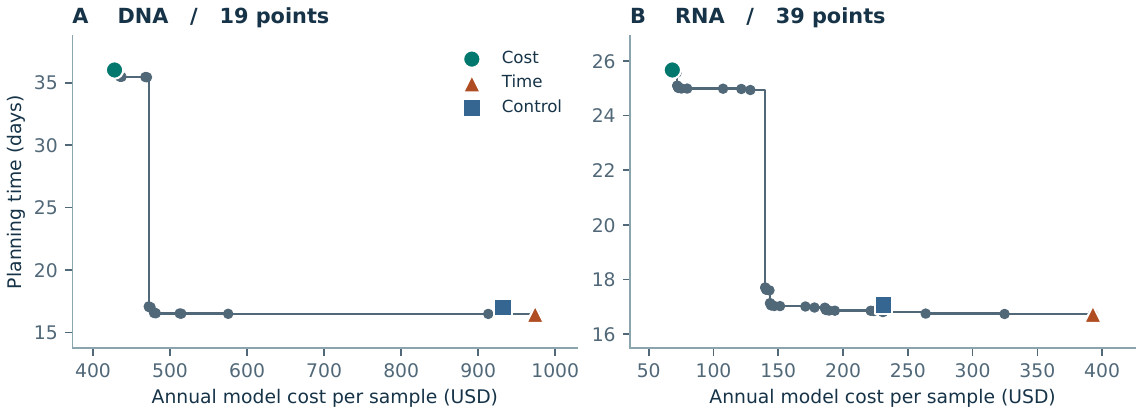}
\caption{Prioritising control can place a design off the annual cost--time frontier. Markers show each objective's choice among 3,456 DNA and 3,840 RNA combinations.}
\label{fig:s2}
\end{figure}

\begin{table}[htbp]
\centering\small
\caption{The least expensive design finished last under both release limits. Prices use decimal rounding to the nearest cent, with ties rounded up. Costs per sample use annual demand without repricing partial batches. Capital covers both services. Times are median days to finish one DNA and twelve RNA slots.}
\label{tab:s1}
\begin{tabular}{lrrrrr}
\toprule
Objective & DNA USD & RNA USD & Capital (M USD) & 14 d & 1 d\\
\midrule
Cost & 427.92 & 68.17 & 0.316 & 106.55 & 29.55\\
Planning time & 973.92 & 392.88 & 3.681 & 87.39 & 11.39\\
Software control & 932.05 & 231.08 & 2.627 & 102.43 & 11.54\\
\bottomrule
\end{tabular}
\end{table}

With one-day release, the time and control designs differed by less than four hours in marginal medians despite a USD 1.054 million capital difference. The cost design outsources sequencing on both lines and RNA computation.

\section{Mapping shared instruments to physical space}
The space a workflow needs depends on the number of physical units it uses, even when several stages name the same model. Both control designs keep all stages in house. Each stage references one or more equipment identifiers. The layout assigns one footprint to each physical unit, including each copy of a model. The discovery comparison instead counts distinct active model identifiers.

\begin{table}[htbp]
\centering\small
\caption{One Flex serves two DNA stages and another serves three RNA stages. The rooms have separate inventories. At the midpoints of the price bands, the annual service fleets require USD 1.766 million and USD 0.861 million in capital, respectively.}
\label{tab:s2}
\begin{tabular}{lll}
\toprule
Stage & DNA service & RNA service\\
\midrule
1\quad Intake & SAM HD storage & SAM HD storage\\
2\quad Extraction & KingFisher Flex & Opentrons Flex\\
3\quad Quality control & NanoDrop and bench kit & Qubit Flex and TapeStation\\
4\quad Library preparation & Opentrons Flex & Opentrons Flex\\
5\quad Pooling & Same Flex as stage 4 & Same Flex as stages 2 and 4\\
6\quad Sequencing & Four AVITI units & One AVITI unit\\
7\quad Computation & Two servers & One server\\
\bottomrule
\end{tabular}
\end{table}

\begin{figure}[htbp]
\centering
\includegraphics[width=.95\linewidth]{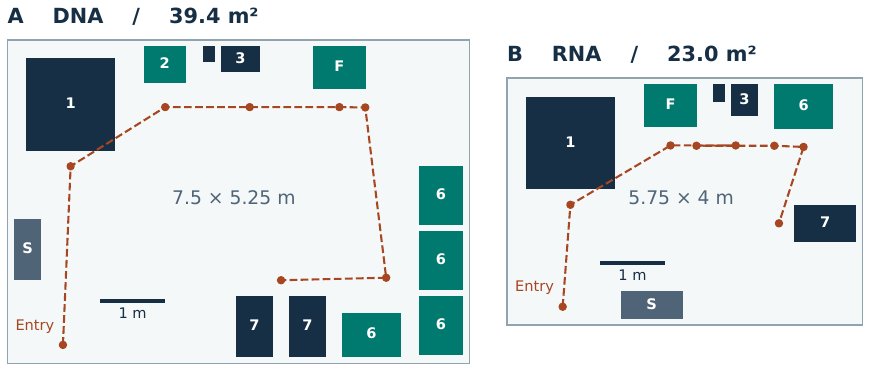}
\caption{The same instrument can serve several stages from one position. Both plans use exported unit coordinates at a common scale and exclude offices. Numbers refer to Table~\ref{tab:s2}, F marks the shared Opentrons Flex and S marks shelving. Small adjacent blocks at stage 3 are quality-control devices. Dashed lines connect service anchors in order without certifying collision-free robot paths.}
\label{fig:s3}
\end{figure}

\subsection{Uncertainty in procurement costs}
Procurement uncertainty affects every copy of the same model together. We make 20,000 draws per design with seed 7. We draw one uniform price per model within its indicative range, independently between models. For the control design the 5th and 95th percentiles are USD 1.546 and 1.985 million for DNA and USD 0.698 and 1.024 million for RNA. These intervals describe the chosen pricing assumptions. They omit correlated procurement discounts, site works and uncertainty in staffing or timing. Neither service needs to be procured to reanalyse the archived data.
\section{What can the experiment identify?}
\subsection{Species identity and parental origin in case 232}
Species identity and parental origin are confounded in the peanut archive. The count matrix uses the first five million paired DNA fragments from SRR5409227 and the first 150,000 RNA reads from each of SRR5409260--71. These archive-order prefixes are convenience samples. The code pairs 31-base contexts from transcripts annotated on the RefSeq assemblies GCF\_000816755.2 and GCF\_000817695.3 with identical flanks and a species-discriminating centre. Unique assignments within each species and at least three contexts per reciprocal gene pair leave 188,845 contexts. The central base must have Phred quality $\geq20$. Each fragment casts at most one vote, and conflicting votes are discarded.

Of 568 eligible pairs, twelve had hybrid RNA fractions below 0.10 and one exceeded 0.90. We pooled three runs per RNA group and calculated $I/(I+D)$ from assignments to \emph{Arachis ipaensis} ($I$) and \emph{A. duranensis} ($D$). Each progenitor control required at least five assignments and 90\% agreement. Both hybrid and tetraploid RNA required at least 20 assignments. Both DNA labels occurred in 473 pairs, including 11 of the 12 low-tail pairs. For all twelve low-tail pairs, the corresponding fractions lay between 0.25 and 0.75 in tetraploid RNA.

\begin{figure}[htbp]
\centering
\includegraphics[width=.98\linewidth]{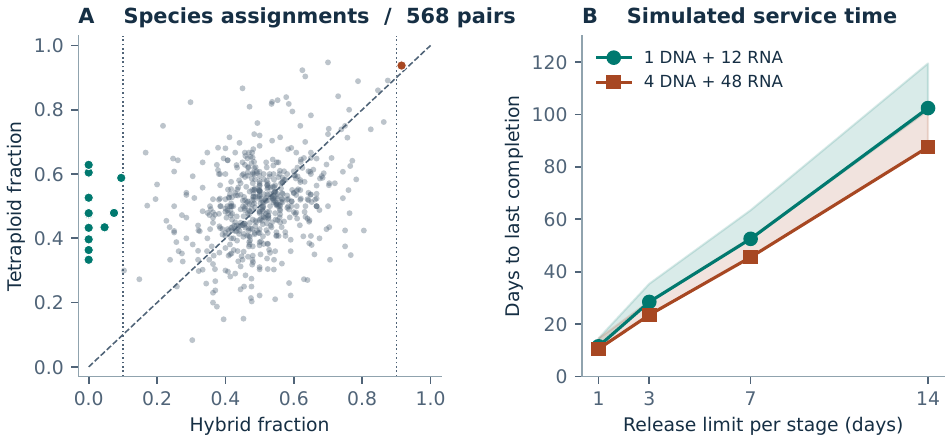}
\caption{The simulation uses the number and type of records, independently of the observed expression fractions. Panel A shows fractions assigned to \emph{A. ipaensis}. Dotted lines mark hybrid thresholds and the diagonal denotes equal fractions. Points overlap. Panel B shows simulated median elapsed times and 10th--90th percentile bands for the archive workload and four times that volume.}
\label{fig:s4}
\end{figure}

Depth and sample selection affect the tail counts. At minimum depths of 10 and 40, respectively, 1,341 and 202 pairs qualify, with 17 and four in the low tail. Only SRR5409265 shares the DNA BioSample identifier. Using this run alone for hybrid RNA at depth 20 leaves 200 pairs, four low and one high. The other RNA records cannot be treated as independent reciprocal crosses.

Swapping parental labels reverses the interpretation without changing the counts. Differences in ploidy, reference bias and regression to the mean after selection can also produce shifts between groups. This analysis neither reconstructs the conjecture's methylation screen nor establishes imprinting. An AI scientist would need to detect this ambiguity before committing resources to more measurements of the same design.

\section{How batch release changes completion time}
Shortening the batch release limit from fourteen days to one saved a median of 90.47 days for the archive-sized project without changing the equipment. Both services start together at 09:00 on day zero with no later arrivals. For workload multiplier $m$ we submit $m$ DNA and $12m$ RNA slots. The fleet and target fills use the fourteen-day sizing assumption. We then vary only the release limit. The endpoint is the later of the two last completions, including the modelled server stage and excluding analyst review. The RNA line adds 100,000 to the paired seed. All 960 individual line runs finished within 26 weeks.

\begin{table}[htbp]
\centering
\caption{A larger project can finish sooner when it fills a batch earlier. Entries give median simulated days to the last service completion over 30 seeds. Multiplying the workload adds no biological observations.}
\label{tab:s3}
\begin{tabular}{lrrrr}
\toprule
&\multicolumn{4}{c}{Release limit per station (days)}\\
\cmidrule(lr){2-5}
DNA + RNA slots & 1 & 3 & 7 & 14\\
\midrule
1 + 12 & 11.54 & 28.47 & 52.54 & 102.43\\
2 + 24 & 11.54 & 28.47 & 52.54 & 102.43\\
4 + 48 & 10.54 & 23.51 & 45.54 & 87.54\\
8 + 96 & 10.54 & 28.47 & 45.54 & 87.54\\
\bottomrule
\end{tabular}
\end{table}

The paired saving differs from the gap between the column medians. At archive scale the median paired reduction was 90.47 days (10th--90th percentiles 90.00--104.89), while the two column medians differed by 90.89 days. Different seeds can occupy the middle ranks under the two policies.

\subsection{Why can a larger cohort finish earlier?}
A small project can incur the same waiting limit at each of seven successive stations on either line. For example, the DNA server's target is four samples and the RNA library preparation target is 48. The fourfold workload reaches both targets. In a simple serial path with seven underfilled stages, changing each release limit by thirteen days changes the nominal waiting budget by 91 days. Shift boundaries, resource availability and retries explain why this arithmetic is only a diagnostic.

The smallest cohort finished earlier with the same median number of batch starts, 14 across both lines under both the one-day and fourteen-day limits. At eightfold volume the corresponding medians were 20 and 20.5. The simulator can therefore expose a change in work as well as in elapsed time. Estimating the price of earlier release would additionally require the cost of partially occupied consumables and the opportunity cost of displacing other users.

\subsection{Limits of the analogy}
The archive defines demand but cannot calibrate the simulated laboratory. The archived DNA run contains approximately 2.89 Gb. The reference whole-genome template assumes roughly 100 Gb per sample, and the RNA template assumes paired reads. The archive lists a HiSeq 2000. Table~\ref{tab:s2} describes a prospective service scenario on different equipment. Its timing, room size and capital estimates are scenario inputs. In a continuously loaded facility, other projects could fill the same queues before a timeout expires.

\section{When can two workflows share equipment?}
Sharing equipment shortened the simulated eight-project schedule, but removing four units erased the gain under a one-day release limit. We take the control design and aggregate per-model demand across the two annual workloads before rounding capacity to whole units. The resulting arrangement removes one automated store, one liquid handler, one sequencer and one server. The purchase estimate falls from USD 2,626,500 to USD 1,824,000, a 30.6\% reduction. To test whether this arithmetic translates to acceptable turnaround, we schedule concurrent projects using the same joint engine as in Table~\ref{tab:3}.

\subsection{Keeping the sharing and purchasing decisions separate}
Shared instruments can serve multiple projects without combining their samples into a batch. Each project contains one DNA job and one RNA job, with all jobs arriving at 09:00. Each job retains its own queues and cannot fill another project's batch. We test dedicated lines with one operator each, a common pool with all 17 units and two operators, and the 13-unit pool with two operators. We use two release limits, three workloads and 30 paired seeds, giving 540 schedules. All finished within 365 days. The endpoint is elapsed time from arrival to final completion across jobs.

\begin{figure}[htbp]
\centering
\includegraphics[width=.99\linewidth]{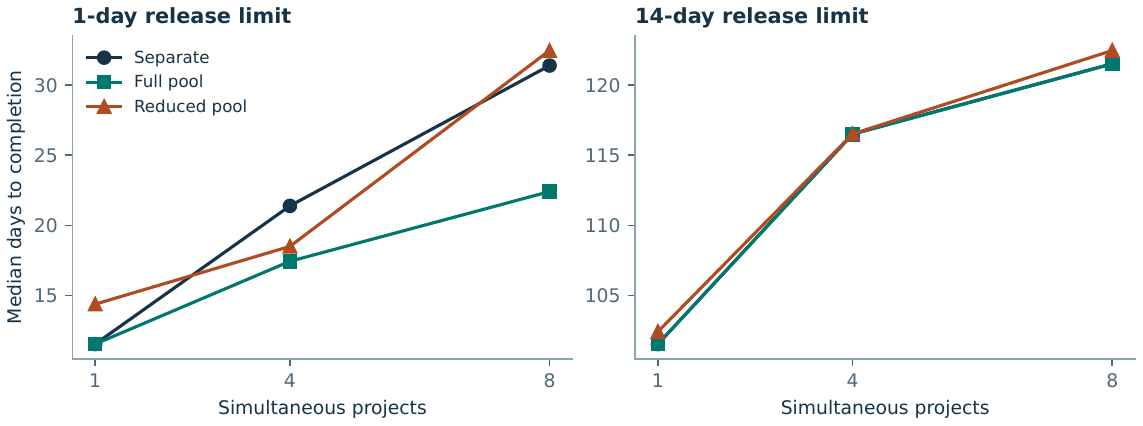}
\caption{With a one-day release limit, the reduced pool outperformed separate lines at four projects but fell behind at eight. Points show medians over seeds and lines connect the three tested loads. The panels use different vertical scales. Each job retains a separate queue.}
\label{fig:s5}
\end{figure}

The full pool remained the fastest at both higher loads under one-day release. At four projects, median times for full, reduced and separate inventories were 17.44, 18.50 and 21.39 days, respectively. At eight projects the full pool finished in 22.41 days and the reduced pool in 32.46, against 31.39 days for separate lines. The reduced pool's paired difference relative to separate lines changed from $-2.89$ days at four projects to $+3.07$ days at eight. These observations bracket a change in ordering for the tested workloads. They do not locate an exact capacity boundary.

Repeated release delays can mask equipment contention. With a fourteen-day limit the eight-project medians were 121.52 days for the full pool and 122.47 days for the reduced pool. The isolated replay and the joint scheduler use different event keys for batch failures. We therefore compare schedules within each engine and avoid interpreting small differences between their baselines.

\section{Changing control flow during operation}
Under continuous arrivals, earlier release shortened turnaround on the same RNA line at the cost of more batch starts. Other users can fill queues before a timeout, so we tested sustained demand over 52 weeks. On each weekday at 09:00 arrivals follow a Poisson distribution with mean $2000/(48\cdot5)$. This uses the sizing model's weekly rate for all 52 weeks, giving about 2,167 expected arrivals rather than an exact annual total of 2,000. Each seed supplies the same arrival stream to three policies.

A midyear change tests how the existing queue affects the response to a new policy. We compare a fourteen-day limit, a switch from fourteen days to one on day 182 and a one-day limit throughout. All three keep the fill targets sized for the fourteen-day limit. At the switch, work in progress continues and queued samples retain their arrival times. We assume an immediate policy change with no installation downtime. This is an operating intervention on an unchanged line.

\begin{figure}[htbp]
\centering
\includegraphics[width=.98\linewidth]{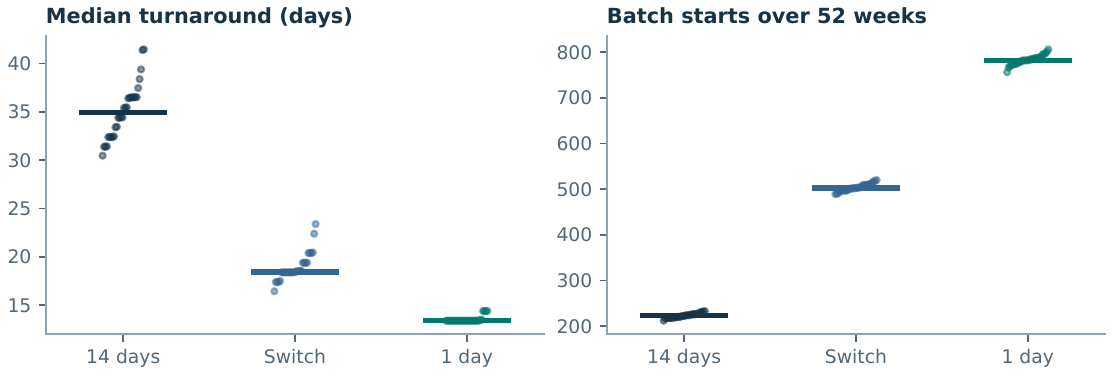}
\caption{Earlier release trades shorter RNA turnaround for more batch starts over the year. Each point represents one seed. Horizontal displacement separates observations without indicating time. Bars mark medians across 30 runs.}
\label{fig:s6}
\end{figure}

\begin{table}[htbp]
\centering\small
\caption{A midyear switch reduced unfinished work but left a long upper tail in turnaround. Entries are medians across runs. Each run includes only completed samples in turnaround percentiles and counts unfinished work at the common horizon. Arrivals equal completions plus work in progress in every run.}
\label{tab:s4}
\begin{tabular}{lrrrr}
\toprule
Policy & Median days & P90 days & Batch starts & Unfinished\\
\midrule
Fourteen days & 34.91 & 46.39 & 222.5 & 213.5\\
Switch at day 182 & 18.43 & 40.91 & 502.5 & 77.5\\
One day & 13.39 & 16.44 & 782.0 & 76.0\\
\bottomrule
\end{tabular}
\end{table}

Shortening the release limit throughout the year reduced the median of within-run median turnaround times by 21.52 days. It also increased median batch starts by a factor of 3.51. The mixed policy retained a long upper tail because its annual distribution includes jobs handled under the fourteen-day rule. A facility concerned with consumables per run or staff interventions would need to price those extra starts before choosing the shortest limit.

The fixed horizon can make a policy with a long queue appear faster. All schedules start empty and omit the remaining time for unfinished work. The slowest samples may therefore be missing from the turnaround distribution. These estimates do not describe steady state.

\end{document}